\pdfoutput=1
\documentclass[letterpaper,twocolumn,10pt]{article}
\usepackage{usenix2019_v3}

\usepackage{tikz}
\usepackage{amsmath}
\usepackage[normalem]{ulem}
\usepackage{subcaption}
\usepackage{graphicx}
\setkeys{Gin}{draft=false}
\graphicspath{{pdfs/}}
\usepackage{enumitem}
\usepackage{pifont}
\usepackage{xcolor}
\usepackage{booktabs}

\usepackage{cleveref}
\crefname{section}{§}{§§}
\Crefname{section}{§}{§§}
\usepackage{bm}
\usepackage{array}
\usepackage{wrapfig}
\usepackage{multirow}
\usepackage{caption}
\usepackage{threeparttable}
\usepackage{diagbox}
\usepackage[most]{tcolorbox}
\usepackage{xspace}
\usepackage{makecell}

\renewcommand{\emph}[1]{\textit{#1}}
\newcommand{\sys}{Pylon\xspace}
\newcolumntype{C}[1]{>{\centering\arraybackslash}m{#1}}

\hypersetup{
  pdftitle={Pylon: Exploiting Video Codec Structure for Efficient Agentic Video Analytics},
  pdfauthor={Wenyan Chen, Yulin Zou, Francisco Romero, Dmitrii Ustiugov}
}

\begin{document}
\sloppypar

\date{}

\title{\sys: Exploiting Video Codec Structure for Efficient Agentic Video Analytics}

\author{
{\rm Wenyan Chen\thanks{Equal contribution.}\textsuperscript{,}\thanks{Corresponding author: wenyan.chen@ntu.edu.sg.}}\\
NTU Singapore
\and
{\rm Yulin Zou\footnotemark[1]}\\
NTU Singapore
\and
{\rm Francisco Romero}\\
Georgia Institute of Technology
\and
{\rm Dmitrii Ustiugov}\\
NTU Singapore
}

\maketitle

\begin{abstract}
Agentic video analytics systems answer queries over long videos via iterative evidence retrieval and vision-language model (VLM) inference. Serving concurrent queries over shared video corpora incurs substantial compute and GPU memory costs for visual encoding and LLM prefilling. Yet our characterization reveals that much of this work is redundant: even distinct queries frequently converge on overlapping video intervals across timescales from seconds to minutes. However, existing evidence organization can yield different visual inputs even for overlapping events, limiting computation sharing, while caching intermediate states competes with active queries for GPU memory. Our key insight is that video codecs already expose frame organization and prediction dependencies to guide execution: keyframes (anchors) delimit query-independent frame ranges, while motion vectors and residuals (deltas) encode how dependent frames derive from their references.

We present \sys, an agentic video analytics system that extends the codec anchor--delta abstraction for visual computation sharing and on-demand state recovery. \sys builds semantic events over keyframe-aligned execution units, preserving activity-level context while aligning semantic retrieval with physical execution. Through this mapping, \sys identifies shared units across concurrent queries and encodes them once while keeping independent LLM contexts. Under limited GPU memory, \sys retains keyframe states as reusable anchors and uses codec deltas to recover dependent-frame visual and key-value states on demand via motion transport and learned correction. Across two VLM families and three long-video benchmarks, \sys achieves 29\% higher goodput, a $1.9\times$ end-to-end query speedup, and a 1-percentage-point accuracy gain on average over the best baseline for each \mbox{metric.}
\end{abstract}

\vspace{-.8em}
\section{Introduction}
\label{sec:intro}
\vspace{-.3em}

Video question answering and agentic analytics over large corpora of long-form videos are becoming increasingly important workloads. 
They span interactive viewer Q\&A over popular recordings such as breaking news, sports broadcasts, and lectures, as well as multi-user engagement over shared surveillance, robotics, and media corpora~\cite{grauman2022ego4d,fu2025videomme,wang2025lvbench,yan2026ava}.
For example, over 140 million users interacted with YouTube's video Q\&A feature, Ask YouTube, in June 2026 alone~\cite{alphabet2026q2}.

\begin{figure}[t]
    \centering
    \vspace{-.5em}
    \includegraphics[width=\linewidth]{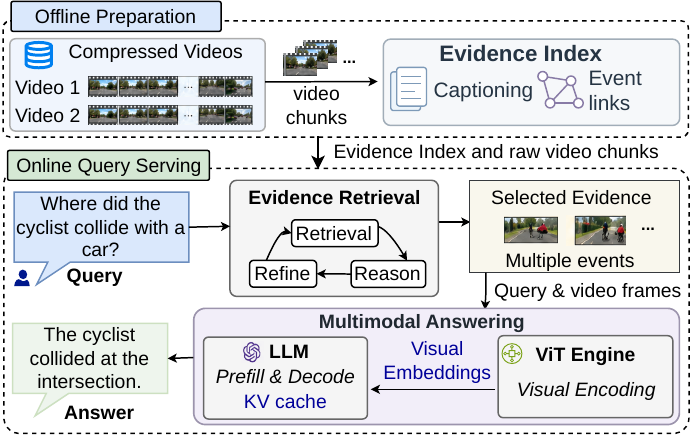}
    \vspace{-2em}
    \caption{Example of an agentic video analytics workflow.}
    \label{fig:workflow}
    \vspace{-1.5em}
\end{figure}

Serving such queries requires locating relevant evidence within hours of video footage~\cite{wang2024videoagent}. To avoid scanning an entire recording per query, agentic video analytics systems follow a two-phase workflow (Fig.~\ref{fig:workflow})~\cite{yan2026ava,ren2026videorag}. Offline, they partition compressed videos into temporal chunks and build an \emph{evidence index} of captions and event links. Online, an agent iteratively searches this index to localize relevant events (\emph{evidence retrieval}), and a vision-language model (VLM) processes frames sampled from those events (\emph{multimodal answering}): a vision transformer (ViT) encodes the frames into visual embeddings, which an LLM prefills into key-value (KV) states to decode an answer. Even with selective retrieval, each query expands its frames into a large number of visual tokens, materializing 4.4$\sim$7.0\,GiB of visual embeddings and KV states. Concurrency over shared corpora~\cite{hsieh2018focus,jiang2018mainstream,kang2022viva,chen2025lvagent,zhang2025dvd,ruan2026cortex} exacerbates these \textbf{\textit{state materialization costs}}: with 16 concurrent queries, visual encoding and LLM prefilling account for 66\% of execution latency, and 32 queries require up to 223\,GiB, exceeding H200 GPU memory (\cref{sec:bottleneck}).

Yet much of this work is redundant: we show that even when users ask distinct questions, their queries converge on overlapping video intervals, with up to 68.7\% of accessed chunks revisited by other queries (\cref{sec:evidence_locality}), some within seconds and others minutes later. Exploiting this \textit{cross-query evidence locality} requires a common unit of visual work that concurrent queries can share and a way to reuse state across later requests without retaining all of it.

\begin{figure}[t]
    \centering
    \includegraphics[width=\linewidth]{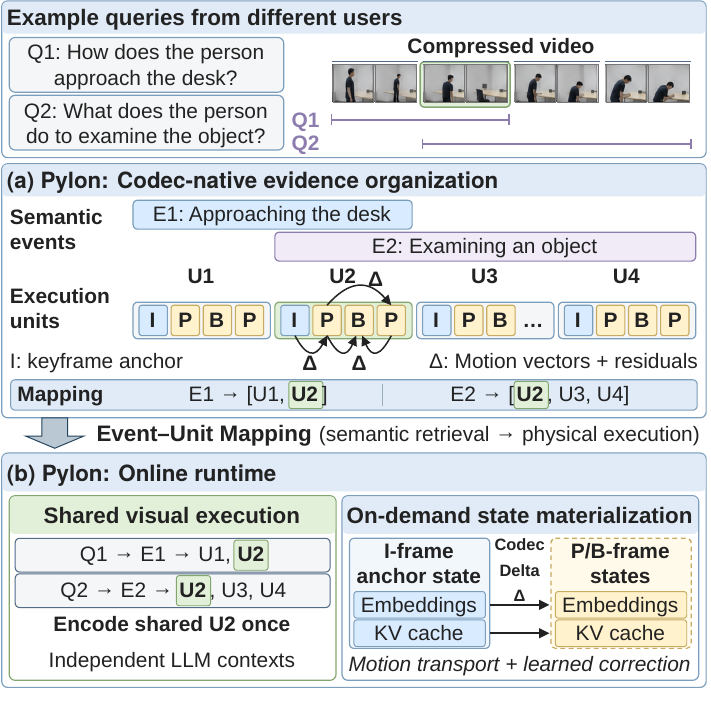}
    \vspace{-2em}
    \caption{Overview of \sys's codec-native execution sharing and anchor--delta state recovery.}
    \label{fig:master-figure}
    \vspace{-1.5em}
\end{figure}

Our key insight is that compressed videos already provide both, through a query-independent structure that \textbf{bridges semantic retrieval and physical execution}.
Video codecs~\cite{wiegand2003overview,sullivan2012overview} organize footage with keyframes (anchors) delimiting stable frame ranges, while encoding inter-frame prediction relative to reference frames through motion vectors and residuals (deltas).
Keyframe-delimited ranges provide units of visual work that every query resolves identically, so the runtime can encode shared visual inputs once across queries.
Deltas describe how dependent frames derive from their references. To recover missing visual and KV states on demand, the runtime can use recorded motion to align stored keyframe states with the dependent frame and then apply a learned correction.

Existing systems miss both opportunities.
Video indexing pipelines partition footage into fixed-duration windows~\cite{yan2026ava,tian2026ego,ren2026videorag} or scene-based segments~\cite{kim2025salova} independently of the underlying codec structure. 
When overlapping semantic events are merged and sampled separately, they can yield different frame selections and temporal groupings, preventing concurrent queries from sharing visual encoding.
Meanwhile, cross-query caching methods reuse previously materialized visual embeddings~\cite{hwang2025dejavu} or multimodal KV states with selective recomputation or rehydration~\cite{yao2025cacheblend,qin2025vlcache,ma2026kamera}.
However, because they still depend on retaining states for the target frames themselves, keeping dense frame-level states resident competes with active queries for limited GPU memory, whereas evicting them incurs recomputation or reload overhead.

To exploit cross-query evidence locality without exhausting GPU memory, we present \textbf{\textit{\sys}}, an agentic video analytics system that extends the \emph{anchor--delta abstraction} of video coding to share visual computation and recover VLM states on demand (Fig.~\ref{fig:master-figure}).
Offline, \sys builds \textbf{codec-native execution units} directly from keyframe boundaries in the compressed bitstream, preserving frame identities and inter-frame prediction chains without scene detection or re-encoding.
To retain activity-level semantics, it captions each unit and merges related units into events through an \textit{Event--Unit Mapping}, ensuring that overlapping events resolve to identical execution units.

At serving time, \sys first groups semantically similar pending queries to expose likely evidence overlap before retrieval.
After each query retrieves its own events, \sys resolves the retrieved events into their constituent execution units
through the Event--Unit Mapping and encodes shared units once while keeping each query's LLM context independent (\textbf{locality-aware cross-query execution}).
To reuse states across later queries under bounded GPU memory, \sys caches only keyframe states as anchors and recovers dependent-frame states on demand (\textbf{anchor--delta state materialization}).
To account for nonlinear state changes, \sys trains lightweight multilayer perceptrons (MLPs) to correct anchor states aligned by codec-guided motion transport.
Visual recovery bypasses dependent-frame encoding, while KV recovery uses layer-wise prediction and selective prefilling to also bypass visual-token prefilling.

We implement \sys on SGLang~\cite{zheng2024sglang} and evaluate it on an NVIDIA H200 GPU across two VLM families (Qwen3-VL and InternVL3) and three long-video benchmarks 
using a production trace~\cite{qiu2025modserve}. Compared with AVA~\cite{yan2026ava} and two caching-enhanced baselines (Scene-CB~\cite{kim2025salova,yao2025cacheblend} and TN-VLC~\cite{soucek2024transnet,qin2025vlcache}), \sys achieves a $1.9\times$ query speedup, 29\% higher goodput, and a one-percentage-point improvement in answer accuracy on average over the strongest baseline for each metric.
Moreover, during runtime, \sys reduces KV-cache footprint by 23\%$\sim$47\% and prefill FLOPs by 35\%$\sim$62\% compared with AVA.
In summary, we make the following contributions:
\begin{itemize}[leftmargin=*,nosep]
    \item We characterize the mismatch between semantic retrieval and frame-level state materialization under concurrent video analytics, revealing substantial cross-query locality alongside severe compute and GPU memory bottlenecks.
    \item We introduce keyframe-aligned execution units that bridge semantic retrieval and physical execution, enabling shared visual encoding across queries while preserving independent reasoning contexts.
    \item We propose anchor--delta state materialization that exploits codec prediction dependencies to enable efficient cross-query state reuse under bounded GPU memory.
\end{itemize}

\vspace{-.8em}
\section{Background}
\label{sec:background}
\vspace{-.2em}

Agentic video analytics systems support complex reasoning over long-form videos through selective evidence retrieval and multimodal inference. As shown in Fig.~\ref{fig:workflow}, these systems construct semantic indexes over archived videos offline, enabling online queries to localize relevant events and access fine-grained visual evidence on demand.

\textbf{Offline evidence indexing.}
Long videos are partitioned into temporal chunks, typically fixed-duration windows~\cite{yan2026ava,tian2026ego,ren2026videorag} or scene-based segments~\cite{kim2025salova,soucek2024transnet}, annotated with captions, embeddings, and timestamps.
To capture semantic and temporal relationships across chunks, existing systems organize chunk-level evidence into semantic events or graph-based representations~\cite{yan2026ava,ren2026videorag,fu2026videostir,jin2026coarse}. We use \emph{event} to denote a logical retrieval unit associated with textual descriptions and one or more source video intervals. The chunk granularity governs both the semantic coverage of indexed descriptions and the volume of textual and visual evidence processed online.

\textbf{Online two-stage execution.}
In the \emph{evidence retrieval} stage, an agent iteratively retrieves and reasons over textual descriptions to localize relevant video intervals~\cite{wang2024videoagent,chen2025lvagent,yan2026ava,qiu2026longvideo}. In the subsequent \emph{multimodal answering} stage, retrieved events are resolved into source video intervals, from which frames are decoded and sampled as inputs to a VLM together with the textual query. The vision transformer (ViT) produces visual embeddings, which are combined with the query's text to form the multimodal input sequence for LLM prefilling and answer decoding.
Multimodal answering materializes two types of intermediate states with different execution dependencies. \emph{Visual embeddings} are independent of query text and depend on frame selection and temporal grouping, whereas LLM's \emph{KV states} additionally depend on the preceding multimodal context and token positions. Both evidence organization and intermediate-state materialization have direct implications for the computation and memory costs of serving video analytics queries.

\vspace{-.8em}
\section{Motivation}
\label{sec:motivation}
\vspace{-.2em}

We characterize the resource demands and evidence access patterns of concurrent video analytics to identify opportunities for improving serving efficiency.

\vspace{-.9em}
\subsection{Video Analytics Under Concurrency}
\label{sec:bottleneck}

Concurrent queries over shared video corpora can arise from bursts of user requests, parallel sub-queries in automated analytics pipelines, and interactive exploration across multiple sessions~\cite{jiang2018mainstream,kang2022viva,chen2025lvagent,hsieh2018focus,zhang2025dvd}. A natural way to serve these queries is to batch model inference across queries during both evidence retrieval and multimodal answering.

Multimodal answering introduces additional computation and memory demands, as the retrieved video frames require visual encoding and expand the LLM input sequence with a large number of visual tokens. To assess how batching accommodates these demands, we focus on multimodal answering, where each batch element comprises a textual query and its retrieved video frames. We profile Qwen3-VL-8B~\cite{bai2025qwen3} on one H200 GPU under increasing query batch sizes, measuring stage-wise execution latency on VideoMME~\cite{fu2025videomme} and the aggregate memory requirements of intermediate states on both VideoMME and LVBench~\cite{wang2025lvbench}.

\begin{figure}[t]
    \centering
    \vspace{-.5em}
    \includegraphics[width=\linewidth]{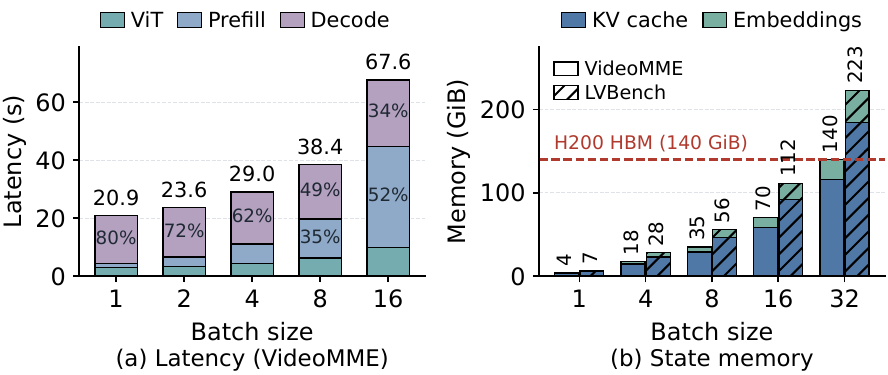}
    \vspace{-1.9em}
    \caption{Multimodal answering bottlenecks of Qwen3-VL-8B under concurrency. (a) Stage-wise latency on VideoMME. (b) Aggregate memory footprint of KV states and visual embeddings on VideoMME and LVBench.}
    \label{fig:concurrency_bottleneck}
    \vspace{-1.3em}
\end{figure}

\textbf{Batching shifts execution costs toward state materialization.}
As shown in Fig.~\ref{fig:concurrency_bottleneck}(a), LLM decoding dominates execution at batch size 1, accounting for 80\% of latency. As the query batch size increases to 8 and 16, visual encoding and LLM prefilling collectively account for 51\% and 66\% of execution latency, respectively. In absolute terms, state materialization latency increases from 4.2\,s to 44.6\,s (10.7$\times$), while decoding latency increases from 16.7\,s to 23.0\,s (1.4$\times$). This shift is primarily driven by LLM prefilling, which processes the growing volume of visual tokens from batched queries and alone accounts for 52\% of execution latency at batch size 16. These results identify state materialization as a major optimization target for serving concurrent video queries.

\textbf{Active-query states leave limited memory for reuse.}
Visual embeddings are transient representations consumed during LLM prefilling, while KV states remain resident throughout LLM decoding. The large number of visual tokens associated with retrieved video evidence substantially increases the KV-cache footprint. 
As shown in Fig.~\ref{fig:concurrency_bottleneck}(b), the memory requirements of both states grow linearly with batch size, reaching 35$\sim$56\,GiB in total at batch size 8 and 140$\sim$223\,GiB at batch size 32 (24$\sim$39\,GiB for visual embeddings and 116$\sim$184\,GiB for KV states).
On LVBench, the KV-cache footprint alone exceeds the available HBM of an H200 GPU before accounting for model weights. The growing memory footprint of active queries thus limits both the number of queries that can be served concurrently and the capacity available for retaining intermediate states for future reuse.

Together, these observations motivate reducing state materialization costs without relying on extensive state caching.

\vspace{-.7em}
\subsection{Cross-Query Evidence Locality}
\label{sec:evidence_locality}

The high cost of state materialization motivates examining whether concurrent queries actually operate on disjoint video frames. To characterize cross-query evidence access patterns, we partition videos into 3\,s chunks following AVA~\cite{yan2026ava} and analyze the evidence retrieved across VideoMME~\cite{fu2025videomme}, LVBench~\cite{wang2025lvbench}, and InfiniBench~\cite{ataallah2025infinibench} by randomly sampled benchmark queries replayed under the scaled multimodal trace (\cref{sec:methodology}).

\begin{figure}[t]
    \centering
    \vspace{-.5em}
    \includegraphics[width=\linewidth]{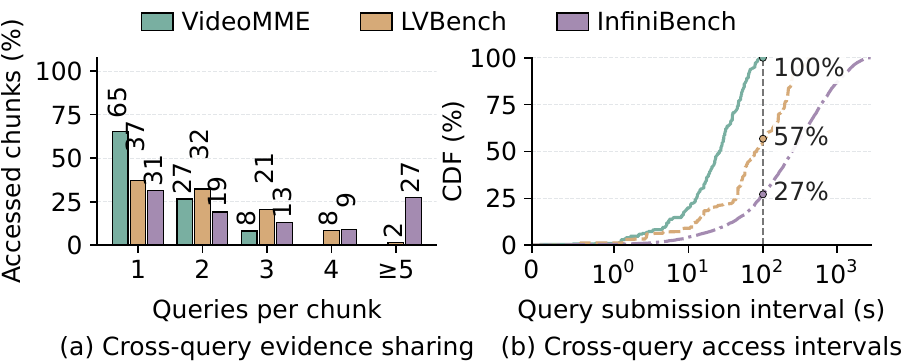}
    \vspace{-1.9em}
    \caption{Cross-query evidence locality. (a) Number of queries accessing each chunk. (b) CDF of submission intervals between consecutive queries accessing the same chunk.}
    \label{fig:cross_query_revisit}
    \vspace{-1.3em}
\end{figure}

\textbf{Distinct queries frequently converge on overlapping video evidence.}
Unlike repeated-prompt reuse, concurrent queries in video analytics often ask semantically distinct questions---such as probing different aspects of the same event, reacting to salient moments in news or sports, or issuing parallel and iterative agentic sub-queries~\cite{agarwal2023boggart,hsieh2018focus,yan2026ava,ruan2026cortex,chen2025lvagent,wang2024videoagent,zhang2025dvd}---yet still converge on common video intervals. We find that 34.8\%, 62.9\%, and 68.7\% of accessed chunks in VideoMME, LVBench, and InfiniBench, respectively, are retrieved by at least two distinct queries (Fig.~\ref{fig:cross_query_revisit}(a)). On InfiniBench, 27.4\% of accessed chunks are accessed by five or more queries, revealing substantial cross-query redundancy to amortize state materialization costs.

\textbf{Evidence revisits span wide timescales under tight memory budgets.}
Fig.~\ref{fig:cross_query_revisit}(b) further shows that repeated accesses to the same video evidence arrive across a wide range of timescales. Queries submitted within seconds of one another can share visual execution directly, whereas a large fraction arrive tens to hundreds of seconds apart: 43\% and 73\% of consecutive cross-query accesses on LVBench and InfiniBench, respectively, have submission-time intervals exceeding 100\,s. These observations reveal two complementary opportunities for exploiting cross-query evidence locality: sharing visual computation among concurrent queries and reusing intermediate states across successive requests without exceeding the limited GPU memory headroom in \cref{sec:bottleneck}.

\vspace{-.7em}
\subsection{Limitations of Existing Approaches}
\label{sec:existing_limitations}
The observed evidence locality offers opportunities to reduce redundant computation under concurrency. However, achieving efficient video analytics under limited GPU memory remains challenging due to limitations in evidence organization and intermediate-state management.

\textbf{Existing evidence organization fails to reconcile semantic retrieval with efficient visual execution.}
Semantic events need to capture coherent activities for accurate retrieval, while underlying video chunks determine the granularity of captioning and visual processing. Fine-grained chunks can fragment continuous activities, whereas coarse segments pull irrelevant frames into multimodal answering. Although semantic event merging (e.g., AVA~\cite{yan2026ava}) helps retrieval capture activities spanning multiple chunks, overlapping events may still undergo independent frame selection and temporal grouping, producing different visual inputs that limit shared encoding across concurrent queries. Exploiting locality therefore requires an organization that preserves activity-level context while exposing consistent visual inputs.

\textbf{Existing state reuse relies on costly retention of materialized states.}
Existing cross-query caching mechanisms reduce redundant computation by retaining previously materialized visual embeddings~\cite{hwang2025dejavu} or context-dependent visual and KV states with selective recomputation or rehydration~\cite{yao2025cacheblend,qin2025vlcache,ma2026kamera}.
Because active queries already consume substantial GPU memory (\cref{sec:bottleneck}), keeping dense frame-level states resident on GPUs competes with ongoing execution, while evicting or offloading them incurs recomputation or reload overhead.
Efficient cross-query reuse must therefore avoid retaining materialized states for every accessed frame without incurring substantial recomputation.

\vspace{-.5em}
\subsection{Codec Structure as an Execution Substrate}
\label{sec:opp_chan}

Our \textit{key insight} is that compressed video codecs~\cite{wiegand2003overview,sullivan2012overview} already expose a query-independent frame organization and inter-frame prediction structure that can bridge semantic retrieval and physical execution. Keyframe-aligned intervals offer natural, shared units of visual work across queries, while the \textbf{\textit{anchor--delta abstraction}} of codecs, treating keyframes as anchors and motion vectors and residuals as deltas, provides a basis for recovering dependent-frame states from retained keyframe anchors.

\begin{figure}[t]
    \centering
    \vspace{-.5em}
    \includegraphics[width=\linewidth]{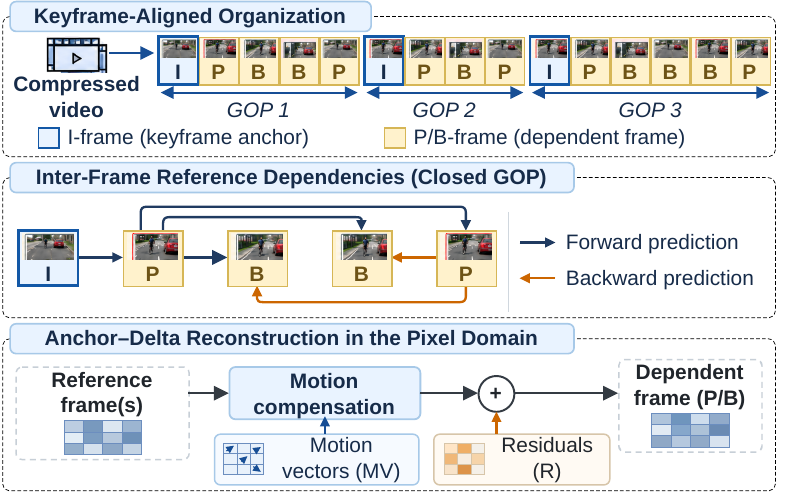}
    \vspace{-1.8em}
    \caption{Keyframe-aligned organization and anchor--delta prediction in compressed video.}
    \label{fig:codec_keyframe}
    \vspace{-1.2em}
\end{figure}

\textbf{Keyframe boundaries connect semantic retrieval with physical execution.}
As shown in Fig.~\ref{fig:codec_keyframe}, video codecs organize frames into groups of pictures (GOPs) anchored by intra-coded keyframes providing references for inter-frame prediction~\cite{wiegand2003overview,sullivan2012overview}. 
We focus on closed GOPs, where prediction dependencies are confined within each GOP.
Under adaptive keyframe placement, encoders insert keyframes near major visual transitions within GOP length limits~\cite{x265docs}, yielding query-independent intervals that align with visual changes and preserve prediction dependencies without extra scene detection or re-encoding. While prior work uses codec structure for storage and retrieval~\cite{haynes2021vss,chi2026gopagen}, these stable intervals also offer a common granularity for turning cross-query locality (\cref{sec:evidence_locality}) into shared visual computation.

\textbf{Codec deltas provide a basis for intermediate-state recovery.}
Inter-coded P- and B-frames encode visual content via motion vectors (MVs) that capture spatial correspondences to reference blocks and residuals that record remaining differences after motion compensation~\cite{wiegand2003overview,sullivan2012overview} (Fig.~\ref{fig:codec_keyframe}). Building on motion-guided feature propagation~\cite{zhu2017deep} and compressed-domain processing~\cite{wu2018compressed,hwang2022cova,zou2026codecsight}, these signals provide a basis for estimating how VLM visual and KV states evolve along prediction dependencies. Recovering dependent-frame states on demand from keyframe anchors can thus reduce encoding and prefilling costs while bounding retained state memory.

\textbf{Design challenges.}
Exploiting cross-query evidence locality using codec structure raises three challenges. First, codec boundaries can fragment continuous activities, so evidence organization must preserve event-level semantics while keeping keyframe-aligned units. Second, evidence overlap is unknown before retrieval, complicating query coordination for shared visual computation. Third, codec deltas capture pixel-domain prediction, whereas visual and layer-wise KV states undergo nonlinear transformations and KV states also depend on query context and token positions. State recovery must therefore cut compute and memory costs while preserving answer accuracy.

\vspace{-.8em}
\section{System Design}
\label{sec:design}

We design \sys, a codec-native serving system that bridges semantic retrieval and physical execution through the anchor--delta abstraction, enabling cross-query computation sharing and on-demand state materialization. \sys aims to reduce query latency and improve goodput under limited GPU memory while preserving answer accuracy.

\vspace{-.8em}
\subsection{System Overview}
\label{sec:system_overview}

\begin{figure}
    \centering
    \includegraphics[width=\linewidth]{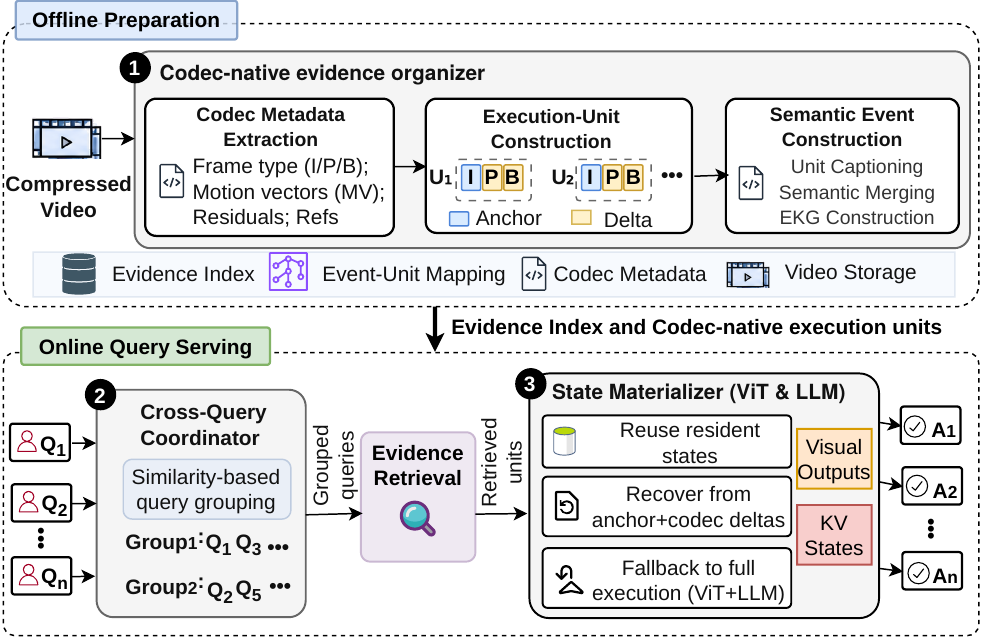}
    \vspace{-1.9em}
    \caption{System architecture overview of \sys.}
    \label{fig:system_overview}
    \vspace{-1.5em}
\end{figure}

Fig.~\ref{fig:system_overview} illustrates the \sys architecture. 
When a video is added to the corpus, the \textbf{\textit{Codec-Native Evidence Organizer}}~\ding{182} parses its compressed bitstream to extract keyframe boundaries and inter-frame prediction metadata (MVs and residuals).
It organizes the video into keyframe-aligned execution units, each preserving its keyframe identity, source-frame range, and codec prediction dependencies. 
To preserve activity-level context, \sys captions individual units and merges adjacent, semantically related units into events, organized in an Event-Knowledge Graph (EKG)~\cite{yan2026ava}. 
The resulting Event--Unit Mapping is stored alongside the evidence index, allowing online queries to resolve retrieved semantic events into physical execution units.

When users submit queries over the corpus, the \textbf{\textit{Cross-Query Coordinator}}~\ding{183} groups semantically similar pending queries to increase the likelihood of evidence overlap. 
Within each group, queries independently retrieve relevant semantic events. 
The coordinator then resolves all selected events into execution units via the Event--Unit Mapping and encodes any unit shared across the group once.
During multimodal answering, the \textbf{\textit{State Materializer}}~\ding{184} keeps keyframe anchors in a capacity-bounded GPU cache and recovers dependent-frame states on demand using codec-guided motion transport followed by lightweight MLP correction. 
State recovery skips visual encoding and, on a KV-anchor hit, also skips LLM prefilling for those visual tokens.
When reusable anchors are unavailable, \sys computes the required states and caches the newly materialized keyframe anchors for future accesses. 
Finally, each query assembles its own multimodal sequence and maintains an independent LLM context for answer decoding.

\vspace{-.8em}
\subsection{Aligning Evidence Retrieval with Codec-Native Execution}
\label{sec:evidence_organization}

\begin{figure}[t]
    \centering
    \includegraphics[width=\linewidth]{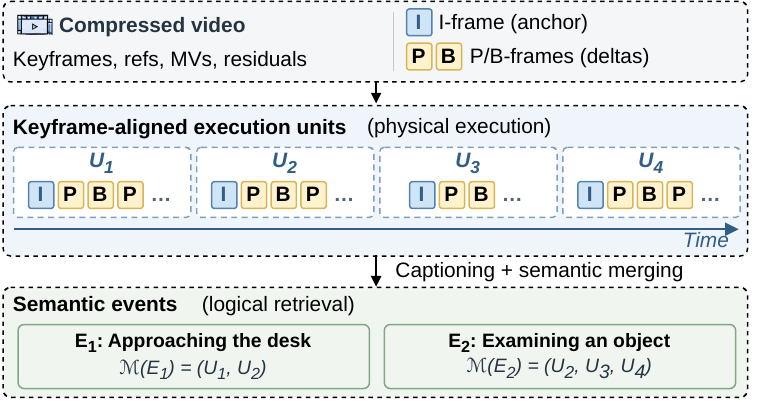}
    \vspace{-1.9em}
    \caption{Mapping semantic events to execution units.}
    \label{fig:event_unit_mapping}
    \vspace{-1.3em}
\end{figure}

Existing evidence organization may yield different visual inputs for overlapping events~\cite{yan2026ava,kim2025salova,ren2026videorag}, limiting cross-query computation sharing. Keyframe-aligned intervals provide query-independent source-frame ranges for physical execution, but codec boundaries may fragment continuous semantic activities (\cref{sec:opp_chan}). 
To reconcile semantic retrieval with physical execution, \sys organizes video evidence at two levels: keyframe-aligned execution units for physical execution and semantic events for logical retrieval (Fig.~\ref{fig:event_unit_mapping}). 
Semantic events can span multiple execution units to preserve activity-level context, while individual units retain their source-frame identities and codec prediction dependencies for computation sharing and state materialization.

\textbf{Codec metadata extraction.}
\sys parses compressed bitstreams directly, without reconstructing pixels, to extract two kinds of metadata: \emph{keyframe positions and timestamps} to delimit execution units, and \emph{inter-frame prediction metadata} (frame types, reference links, MVs, and residuals) for on-demand state recovery.
Under adaptive keyframe placement, encoders insert keyframes at major visual transitions within the maximum GOP duration (e.g., 3\,s, \cref{sec:opp_chan}), giving natural unit boundaries without a separate scene detector.

\textbf{Constructing keyframe-aligned execution units.}
Fixed-duration partitioning~\cite{tian2026ego,ren2026videorag,yan2026ava} may separate dependent frames from their keyframe anchors, complicating state recovery across chunk boundaries. Conversely, combining multiple keyframe intervals into a single execution unit coarsens the granularity of computation sharing and may introduce irrelevant visual inputs. To provide a common granularity for computation sharing while retaining the prediction structure needed for state recovery, \sys partitions each video at successive keyframe boundaries, associating each execution unit with a single keyframe anchor. Given encoder-generated keyframes $I_1,I_2,\ldots$, execution unit $U_i$ covers the source frames from $I_i$ up to, but excluding, $I_{i+1}$ in presentation order, with the final unit extending to the end of the video. Each keyframe thus belongs exclusively to the unit it anchors, and each unit is uniquely identified by its source video and starting keyframe.

An execution unit records its source-frame and timestamp ranges, keyframe identity, and references to the associated codec metadata. 
It also defines a fixed, query-independent mapping to its sampled frames and temporal groupings, ensuring identical visual inputs whenever the unit is referenced.
The keyframe provides a candidate anchor for state materialization, while dependent frames retain their original reference relationships and codec deltas. These properties allow the runtime to identify compatible visual computation and associate dependent-frame states with their corresponding anchors.

\textbf{Semantic event construction and mapping.}
To preserve activity-level context across keyframe boundaries, \sys constructs semantic events over keyframe-aligned execution units. \sys generates descriptions for individual units using a captioning VLM and merges adjacent units into semantic events based on pairwise BERTScore similarity~\cite{zhang2019bertscore}. The VLM further summarizes each event, extracting entities and relationships to construct an EKG~\cite{yan2026ava}.

Unlike AVA, which retrieves merged events as variable-length intervals without preserving physical chunk alignment, \sys maintains an \textit{Event--Unit Mapping} to retain execution-unit identities during semantic merging. For a semantic event $E_j$ spanning consecutive execution units $U_s,\ldots,U_t$, the mapping records its constituent units in presentation order:
\vspace{-1em}
\begin{equation}
\label{eq:event_unit_mapping}
\mathcal{M}(E_j)=(U_s,U_{s+1},\ldots,U_t).
\vspace{-.3em}
\end{equation}
\sys stores this mapping alongside the evidence index, allowing the runtime to identify common execution units with consistent visual encoder inputs across independently retrieved events. This decoupling of semantic retrieval and physical execution provides the basis for locality-aware cross-query execution in \cref{sec:shared_execution}.

\begin{figure}[t]
    \centering
    \includegraphics[width=\linewidth]{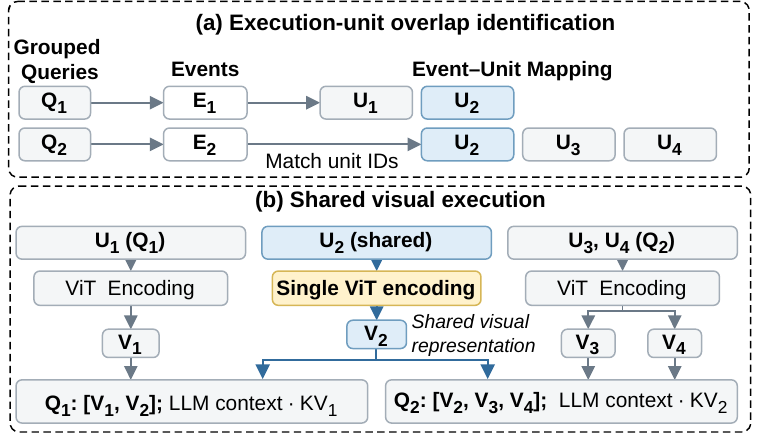}
    \vspace{-1.9em}
    \caption{Cross-query visual execution sharing over common execution units.}
    \label{fig:cross_query_sharing}
    \vspace{-1.3em}
\end{figure}

\vspace{-.7em}
\subsection{Exploiting Cross-Query Evidence Locality}
\label{sec:shared_execution}
Using the \textit{Event--Unit Mapping} (\cref{sec:evidence_organization}), \sys groups semantically similar queries before retrieval to increase evidence overlap. After retrieval, it encodes shared execution units once while preserving independent LLM contexts.

\textbf{Similarity-guided query grouping.}
Actual evidence overlaps are unknown before retrieval, so serving incoming queries strictly in arrival order can miss opportunities to share visual work. Inspired by query grouping in retrieval systems~\cite{jeong2025cagr} and semantic caching~\cite{ruan2026cortex}, the \emph{Cross-Query Coordinator} uses semantic query similarity as a proxy for potential evidence overlap. 
\sys represents each query using a dense text embedding and measures pairwise cosine similarity~\cite{reimers2019sentence}. The coordinator selects an ungrouped query and groups it with the most similar pending queries, subject to group-size and waiting-time limits. Grouped queries that retrieve no common execution units proceed independently without sharing visual computation. We evaluate the effectiveness of cosine-based grouping in \cref{sec:sensitivity}.

\textbf{Execution-unit overlap identification.}
Queries within each group independently perform evidence retrieval to identify and rank relevant semantic events. After retrieval, the coordinator resolves the selected events into their constituent execution units through the \textit{Event--Unit Mapping} (Fig.~\ref{fig:cross_query_sharing}(a)). Each execution unit defines a fixed, query-independent mapping to its sampled frames and temporal groupings. Matching unit identities therefore exposes shared visual encoder inputs across queries under the same model configuration, even when they retrieve different combinations of events.

\textbf{Shared visual execution.}
To eliminate redundant visual encoding, the \emph{Cross-Query Coordinator} consolidates visual encoding requests for common execution units and shares the resulting visual representations across the corresponding queries. As illustrated in Fig.~\ref{fig:cross_query_sharing}(b), two queries within the same group retrieve events $E_1$ and $E_2$, respectively, both containing execution unit $U_2$. \sys encodes $U_2$ once and shares its visual representation $V_2$ across both queries. Each query assembles its multimodal sequence in the original evidence order and maintains an independent LLM context, since KV states depend on the preceding multimodal context and token positions. Anchor--delta state materialization further reduces the cost of generating visual and KV states (\cref{sec:state_rematerialization}).

\vspace{-.5em}
\subsection{Efficient State Materialization via Anchor--Delta Recovery}
\label{sec:state_rematerialization}

Cross-query execution in \cref{sec:shared_execution} eliminates redundant visual encoding over common execution units. However, materializing visual embeddings and KV states remains expensive. 
In~\cref{sec:bottleneck}, visual encoding and LLM prefilling account for 44.6\,s (66\%) of execution latency with 16 concurrent queries, while the intermediate states of 32 queries require an estimated 140$\sim$223\,GiB of GPU memory. To reduce both computation and state-retention costs under limited GPU memory, \emph{State Materializer} retains keyframe states as reusable anchors and recovers dependent-frame states on demand.

\begin{figure}[t]
    \centering
    \includegraphics[width=\linewidth]{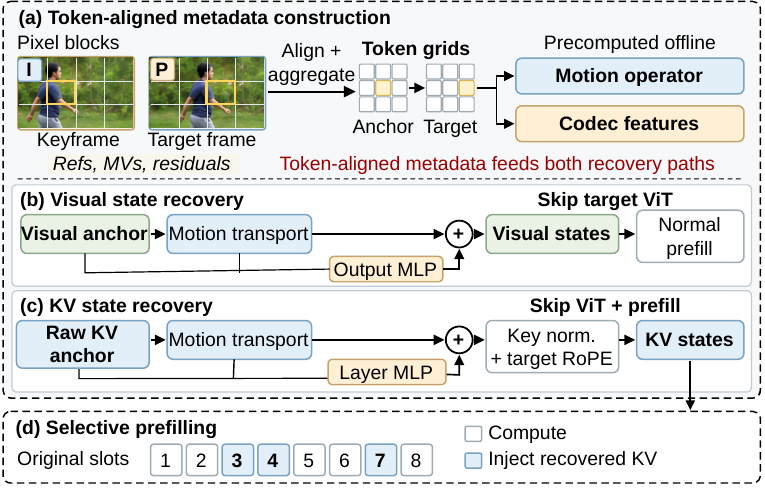}
    \vspace{-1.8em}
    \caption{Anchor--delta state materialization through codec-guided motion transport and learned correction.}
   \label{fig:codec_recovery}
    \vspace{-1.2em}
\end{figure}

As shown in Fig.~\ref{fig:codec_recovery}, to use pixel-level codec information for VLM state recovery, \sys constructs token-aligned motion operators and codec features offline. 
During serving, \sys uses motion transport to map keyframe states to each dependent frame's spatial token positions and applies learned correction to account for changes that motion alone cannot capture.
Visual state recovery bypasses dependent-frame encoding, while KV state recovery combined with selective prefilling additionally bypasses prefilling computation for the corresponding visual tokens. This mechanism complements existing visual-token pruning~\cite{tao2025dycoke,liu2025keyframe} and KV retrieval or compression techniques~\cite{chen2026streamkv,xiao2026mukv}.

\textbf{Token-aligned metadata construction.}
In compressed videos, P- and B-frames are predicted from their reference frames using MVs, 
often forming multi-hop prediction chains rooted at a keyframe (I-frame). However, codec MVs operate at pixel-block granularity, whereas VLM states are organized on a visual token grid. To bridge this granularity mismatch, \sys overlays the model's visual token grid onto each dependent frame $d$ and aggregates the MVs and prediction weights of the pixel blocks falling inside each target token (Fig.~\ref{fig:codec_recovery}(a)). Let $\mathcal{R}(d)$ denote the set of reference frames for frame $d$. For each reference frame $b \in \mathcal{R}(d)$, this block-to-token aggregation yields a sparse token-to-token matrix $T_{b \to d}$ whose entries weight how tokens in frame $b$ contribute to each token in frame $d$.

At runtime, only keyframe states are cached, so \sys collapses multi-hop and multi-reference prediction chains into a single direct operator $W_d$ from the unit's keyframe anchor $a$ to frame $d$. Starting from $W_a = I$, \sys computes $W_d$ recursively in decoding order, ensuring that $W_b$ is already available for every $b \in \mathcal{R}(d)$:
\vspace{-.7em}
\begin{equation}
\label{eq:motion_transport}
W_d = \sum_{b \in \mathcal{R}(d)} T_{b \to d} W_b.
\vspace{-.7em}
\end{equation}
Multiplying $W_d$ by the anchor state maps keyframe features directly to frame $d$'s token grid in one step, accounting for indirect dependencies through intermediate reference frames.

Motion alignment alone cannot fully capture new visual content or nonlinear model transformations. To guide the correction of these remaining differences, \sys constructs a token-aligned codec feature descriptor $Z_d$ from per-token residual energy, motion magnitudes, block prediction types, and frame types. Both $W_d$ and $Z_d$ are precomputed offline according to the model's token layout. During serving, \sys applies $W_d$ to the anchor states and feeds the transported states, spatially pooled anchor features, and codec descriptors into a lightweight MLP predictor to estimate an additive correction. This mechanism forms the basis for both visual and KV state recovery.

\textbf{Visual state recovery.}
To bypass dependent-frame encoding, \sys applies motion transport and learned correction to keyframe visual representations (Fig.~\ref{fig:codec_recovery}(b)). Let $H_a$ denote the keyframe anchor's visual representation. Given the motion-transported representation $\widetilde{H}_d = W_d H_a$, \sys estimates the dependent-frame representation as:
\vspace{-.7em}
\begin{equation}
\label{eq:visual_recovery}
\widehat{H}_d
=
\widetilde{H}_d
+
f\!\left(
\widetilde{H}_d, H_a, Z_d
\right),
\vspace{-.7em}
\end{equation}
where $f$ learns the residual correction. When a VLM exposes multiple visual outputs to the LLM (e.g., final embeddings and intermediate ViT features in Qwen3-VL), \sys applies Eq.~\ref{eq:visual_recovery} with a separate predictor per output to accommodate their distinct feature distributions.
The recovered representations preserve the model's expected token layout and are supplied to the corresponding downstream consumers, bypassing dependent-frame encoding without reducing visual-token coverage. Visual encoder outputs are independent of query text, allowing recovered representations to be shared across concurrent queries accessing the same unit.

\textbf{KV state recovery.}
Although visual state recovery reduces encoder computation, the recovered representations still need to pass through LLM prefilling to materialize layer-wise KV states. To further reduce prefilling costs, \sys extends codec-guided motion transport and learned correction to KV states (Fig.~\ref{fig:codec_recovery}(c)).

\begin{figure}[t]
    \centering
    \vspace{-.3em}
    \includegraphics[width=\linewidth]{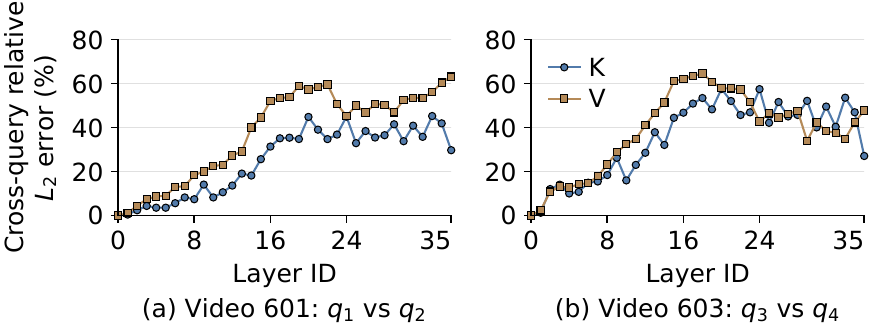}
    \vspace{-2em}
    \caption{Layer-wise K/V differences between queries sharing a video chunk in VideoMME after positional alignment.}
    \label{fig:shared_evidence_kv}
    \vspace{-1.4em}
\end{figure}

Unlike visual representations, recovering dependent-frame KV states from a cached keyframe anchor is more challenging because each decoder layer's KV states depend on both the preceding multimodal context and token positions. Even for identical visual inputs across different queries, prior work shows that context shifts cause KV states to diverge~\cite{yao2025cacheblend,zhao2025mpic,ma2026kamera} and that decoder layers exhibit distinct sensitivities to reuse errors~\cite{qin2025vlcache}.
We observe similar layer-wise discrepancies in long-video analytics. Fig.~\ref{fig:shared_evidence_kv} compares the K/V states of query pairs retrieving the same video chunk in VideoMME. Even after positional alignment, the discrepancies vary substantially across decoder layers and between keys and values, motivating layer-specific recovery predictors alongside explicit positional alignment.

For each decoder layer $\ell$, \sys caches the keyframe anchor's raw K/V states captured from an earlier query as $S_a^{\ell} = [\bar{K}_a^{\ell} \Vert V_a^{\ell}]$, where $\bar{K}_a^{\ell}$ denotes keys prior to key normalization and positional encoding. Given the motion-transported state $\widetilde{S}_d^{\ell} = W_d S_a^{\ell}$, \sys estimates the raw K/V states of dependent frame $d$ as
\vspace{-.8em}
\begin{equation}
\label{eq:kv_recovery}
\widehat{S}_d^{\ell}
=
\widetilde{S}_d^{\ell}
+
g_\ell\!\left(
\widetilde{S}_d^{\ell}, S_a^{\ell}, Z_d
\right),
\vspace{-.7em}
\end{equation}
where $g_\ell$ learns a layer-specific correction from the transported KV states, spatially pooled anchor features, and codec descriptors. \sys splits $\widehat{S}_d^{\ell}$ into raw keys and values, then applies model-specific key normalization (when applicable) and rotary positional embeddings (RoPE)~\cite{su2024roformer} at the target query's sequence positions to both reused anchor keys and recovered dependent-frame keys, while values require no positional transformation.

\textbf{Predictor design.}
Motion transport captures spatial correspondences but cannot fully model nonlinear changes in VLM states. 
To estimate the remaining state differences with low inference overhead, \sys implements the correction mappings $f$ and $g_\ell$ using separate MLP predictors~\cite{rumelhart1986learning} for each visual output and decoder layer, based on our comparison of regression methods (\cref{sec:sensitivity}). 
Offline calibration and fallback full-execution samples provide reference states for predictor initialization and optional updates.
\sys performs predictor updates asynchronously on CPUs while executing state recovery on GPUs, decoupling predictor training from the online serving critical path. Overall, anchor--delta state materialization achieves a 1.11$\sim$1.8$\times$ query speedup with answer accuracy losses limited to 0.6$\sim$0.7\,pp (\cref{sec:each_comp}).

\textbf{Selective prefilling.}
To bypass prefilling for reused and recovered visual tokens, the runtime needs to make their KV states available to attention at their original sequence positions. Conventional prefilling computes layer-wise states for all uncached input tokens. \sys instead excludes visual tokens with available KV states at all decoder layers from prefilling (Fig.~\ref{fig:codec_recovery}(d)). The remaining active tokens are partitioned into contiguous segments according to their original sequence positions. At each decoder layer, \sys injects reusable and recovered KV states into their corresponding slots in the paged KV cache and processes the active segments. Attention preserves the original causal structure, allowing active tokens to attend to both preceding computed and injected KV states. The final prompt token remains active to produce the logits required for answer generation. Subsequent autoregressive decoding follows the native serving engine.

\textbf{Anchor management and recovery coordination.}
To enable cross-query state reuse under limited GPU memory, \sys maintains visual and KV anchors indexed by the keyframe identities established in \cref{sec:evidence_organization}. Upon the first access to a keyframe, \sys performs visual encoding and prefilling to compute its visual representations and raw KV states, which are retained as reusable anchors. For subsequent accesses, \sys looks up the corresponding anchors using the keyframe identity. When a cached KV anchor is available and the dependent frames have valid 
prediction metadata rooted at that keyframe, \sys reuses the keyframe KV states and recovers dependent-frame KV states, bypassing visual encoding and LLM prefilling for the corresponding visual tokens. Otherwise, \sys reuses compatible resident visual representations or recovers dependent-frame representations from cached or newly computed visual anchors before regular LLM prefilling. When codec prediction metadata is unavailable, \sys falls back to full execution. Newly computed keyframe states are cached for future accesses.

\sys reserves a bounded amount of GPU memory for visual and KV anchors and manages their residency using a least recently used (LRU) eviction policy. Evicted anchors are regenerated as needed. Dependent-frame states are materialized on demand and excluded from the anchor cache. Request-local visual representations are released after prefilling, while KV states remain in the native KV cache throughout autoregressive decoding. Separating reusable anchors from active-request states reduces state retention costs while preserving the states needed for ongoing execution.
\vspace{-.8em}
\section{Implementation}
\label{sec:implementation}
\vspace{-.3em}

We implement \sys on top of SGLang~\cite{zheng2024sglang} with approximately 9,000 lines of Python and 1,400 lines of C code.
For H.264/AVC metadata extraction, we customize FFmpeg's \texttt{libavcodec} decoder to parse frame types, reference dependencies, motion vectors, and transform residuals directly from the compressed bitstream without pixel reconstruction or loop filtering.
Our modifications to SGLang enable selective prefilling and layer-wise KV injection into its native paged KV cache, leveraging FlashAttention-3~\cite{shah2024flashattention} to compute attention over active token segments.

We adapt the state recovery mechanism to model-specific visual-token layouts and state dimensions, instantiating a separate visual predictor for each visual output and a KV predictor for each decoder layer. Each predictor uses rank-32 principal component analysis (PCA)~\cite{jolliffe2016principal} for feature projection and an MLP with a hidden dimension of 512. For each model family, we initialize a single set of predictors using reference states collected from the training subsets of the evaluated benchmarks (\cref{sec:methodology}) and reuse them across workloads and serving configurations. Predictor inference runs on GPUs, while asynchronous predictor updates run on CPUs.
By default, \sys groups up to eight queries within a 10\,s grouping window and selects the top two ranked events for multimodal answering. The GPU anchor cache store has a capacity of 20\,GiB. These parameters are configurable according to workload characteristics and resource budgets. 
We used OpenAI Codex to assist with the implementation of \sys.
\vspace{-.8em}
\section{Evaluation}
\label{sec:evaluation}

\vspace{-.7em}
\subsection{Experimental Settings}
\label{sec:methodology}

\textbf{Testbed and models.}
We evaluate \sys on a server with one NVIDIA H200 GPU (140\,GiB HBM) and 64 Intel Xeon (Cooper Lake) vCPUs, running SGLang 0.5.12 on CUDA 13.0 (driver 580.178.04). 
We evaluate two VLM families, Qwen3-VL and InternVL3, with their model configurations summarized in Tab.~\ref{tab:model_config}.

\begin{table}[t]
    \centering
    \small
    \setlength{\tabcolsep}{3pt}
    \renewcommand{\arraystretch}{1.1}
    \caption{Model configurations for agentic video analytics.}
    \label{tab:model_config}
    \vspace{-1em}
    \resizebox{\linewidth}{!}{
    \begin{tabular}{cccc}
        \toprule
        \textbf{Model Family} & \textbf{Captioning} & \textbf{Evidence Retrieval} & \textbf{Multimodal Answering} \\
        \midrule
        Qwen3-VL~\cite{bai2025qwen3} & Qwen3-VL-8B & Qwen3.5-27B & Qwen3-VL-8B \\
        InternVL3~\cite{zhu2025internvl3} & InternVL3-8B & InternVL3-14B & InternVL3-8B \\
        \bottomrule
    \end{tabular}
    }
    \vspace{-1.7em}
\end{table}

\textbf{Workloads and request arrivals.}
We evaluate multiple-choice question answering across three long-video benchmarks: the long-video subset of \emph{VideoMME}~\cite{fu2025videomme} (300 videos, 900 queries, 30$\sim$60\,min), \emph{LVBench}~\cite{wang2025lvbench} (103 videos, 1,549 queries, 30$\sim$120\,min), and the multiple-choice validation subset of \emph{InfiniBench}~\cite{ataallah2025infinibench} (110 videos, 2,330 queries, 18$\sim$105\,min). Source video frame rates range from 1 to 30 FPS.
For each benchmark, we randomly sample 300 queries without replacement, reserve 30\% for predictor initialization, and use all 300 queries for serving evaluation. 
Request arrivals replay the Azure multimodal inference trace from ModServe~\cite{qiu2025modserve}, scaling inter-arrival intervals by 50$\times$ for our single-GPU testbed (1.72 queries/min on average).

\textbf{Baselines.}
We compare \sys against three end-to-end baselines. \textit{\textbf{AVA}}~\cite{yan2026ava} partitions videos into fixed 3\,s chunks, captions and merges semantically related chunks into events for iterative retrieval, with independent VLM execution across queries. To evaluate alternative combinations of evidence organization and state reuse, we construct two additional baselines. \textit{\textbf{Scene-CB}} combines SALOVA's~\cite{kim2025salova} scene-based segmentation with CacheBlend's~\cite{yao2025cacheblend} non-prefix KV reuse and 15\% token recomputation. \textit{\textbf{TN-VLC}} combines TransNetV2's~\cite{soucek2024transnet} shot-boundary detection with VLCache's~\cite{qin2025vlcache} visual and KV state reuse and 3\% token recomputation. Both caching-enhanced baselines use hash-based exact frame matching.

\textbf{Metrics.}
We evaluate end-to-end serving performance using answer accuracy, query latency, and goodput. Answer accuracy measures the percentage of queries for which the VLM selects the ground-truth answer choice. Query latency measures the elapsed time from query submission to final answer completion. Goodput measures the number of correctly answered queries completed per minute, jointly capturing serving efficiency and answer quality.

\vspace{-.7em}
\subsection{End-to-End Serving Performance}
\label{sec:e2e}

\begin{figure}[t]
    \centering
    \includegraphics[width=\linewidth]{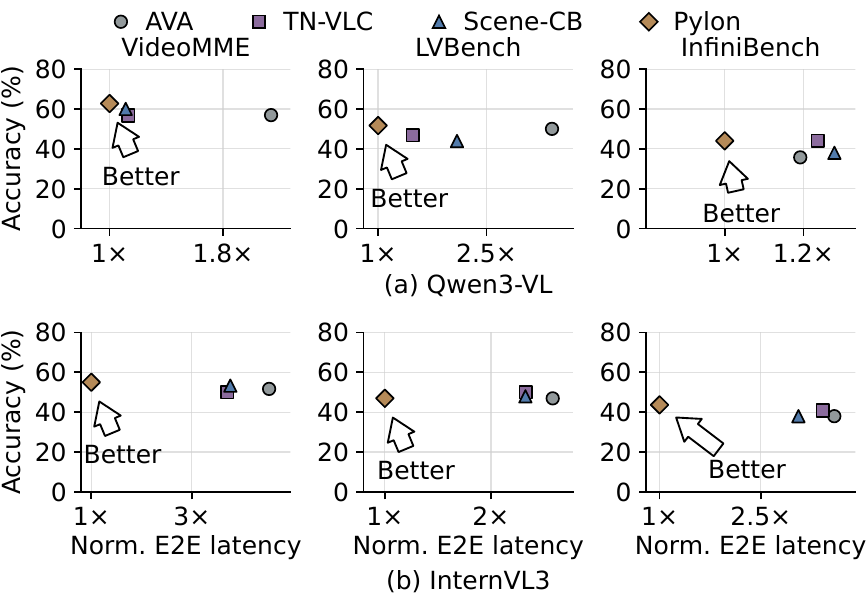}
    \vspace{-1.9em}
    \caption{Answer accuracy and normalized end-to-end query latency (relative to \sys). 
    }
    \vspace{-1em}
    \label{fig:e2e_latency_accuracy}
\end{figure}

\textbf{Query latency and answer accuracy.}
Fig.~\ref{fig:e2e_latency_accuracy} shows that \sys achieves the lowest query latency across all six model--benchmark configurations, delivering a mean speedup of 1.9$\times$ and up to 3.7$\times$ over the fastest baseline. These gains stem from smaller retrieved inputs, shared cross-query visual encoding, and on-demand state recovery. InternVL3 sees larger gains mainly during multimodal answering, which accounts for 80.5\% of its InfiniBench latency savings compared with 20.3\% for Qwen3-VL.

\sys achieves the highest accuracy in four configurations and matches or exceeds AVA in all six, gaining up to 8.3 percentage points (pp) on InfiniBench with Qwen3-VL. Codec-native evidence organization lifts accuracy while processing less evidence, whereas anchor--delta recovery preserves visual-token coverage despite approximation errors. TN-VLC achieves 0.1\,pp higher accuracy on InfiniBench with Qwen3-VL and 3.1\,pp on LVBench with InternVL3, both at higher query latency. Overall, \sys lowers latency across all six workloads while improving accuracy by 1.0\,pp on average over the most accurate baseline in each configuration.

\begin{figure}[t]
    \centering
    \includegraphics[width=\linewidth]{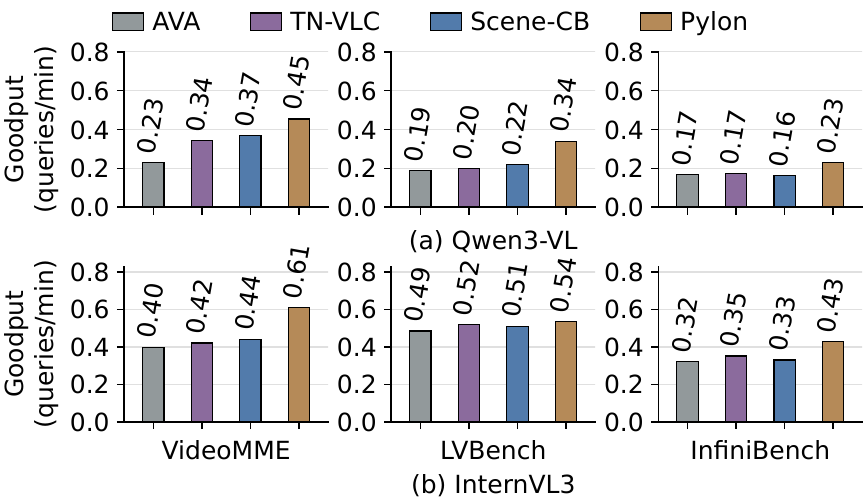}
    \vspace{-1.9em}
    \caption{Goodput across different workloads and models.}
    \vspace{-1.2em}
    \label{fig:e2e_goodput}
\end{figure}

\textbf{Goodput.}
Fig.~\ref{fig:e2e_goodput} shows that \sys achieves the highest goodput across all six configurations, outperforming the strongest baseline by 28.5\% on geometric mean (up to 54.5\%). The largest gain occurs on LVBench with Qwen3-VL (0.22 to 0.34 correct queries/min), where shared execution and state recovery yield their largest latency reductions (\cref{sec:each_comp}). With InternVL3, \sys peaks at 0.61 correct queries/min on VideoMME, 38.6\% above Scene-CB. By processing fewer evidence tokens, sharing visual encoding, and recovering states from keyframe anchors, \sys lowers GPU compute and memory demand without sacrificing accuracy, translating into higher correct-query completion rates across all workloads.

\begin{figure}[t]
    \centering
    \includegraphics[width=\linewidth]{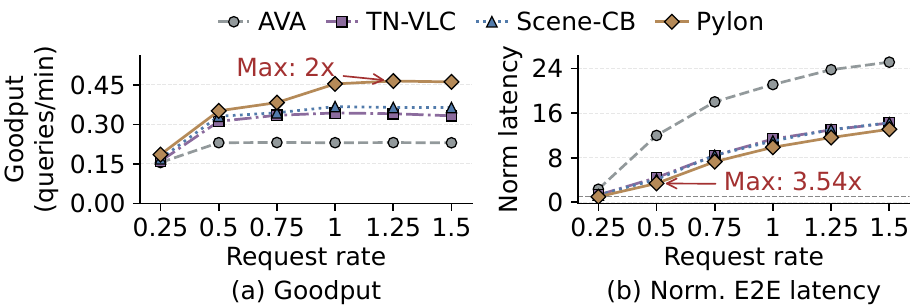}
    \vspace{-1.9em}
    \caption{Goodput and end-to-end latency under varying request rates. Rates are normalized to the default arrival rate, and latency to the global minimum.}
    \vspace{-1em}
    \label{fig:varying_load}
\end{figure}

\textbf{Performance under varying load.}
Fig.~\ref{fig:varying_load} evaluates \sys with Qwen3-VL on VideoMME, varying load from $0.25\times$ to $1.5\times$ the default arrival rate (\cref{sec:methodology}) by scaling inter-arrival intervals.
Answer accuracy remains unchanged across rates. At $0.25\times$, all systems achieve similar goodput below capacity.
AVA saturates at $0.5\times$, while TN-VLC and Scene-CB plateau at higher loads as GPU memory limits concurrency, with further load mainly adding queuing delay.
By reducing state memory and redundant VLM computation, \sys delays saturation and sustains up to 2$\times$ goodput and a 3.54$\times$ latency speedup.

\vspace{-.7em}
\subsection{Sources of Performance Gains}
\label{sec:each_comp}

\begin{figure}[t]
    \centering
    \includegraphics[width=\linewidth]{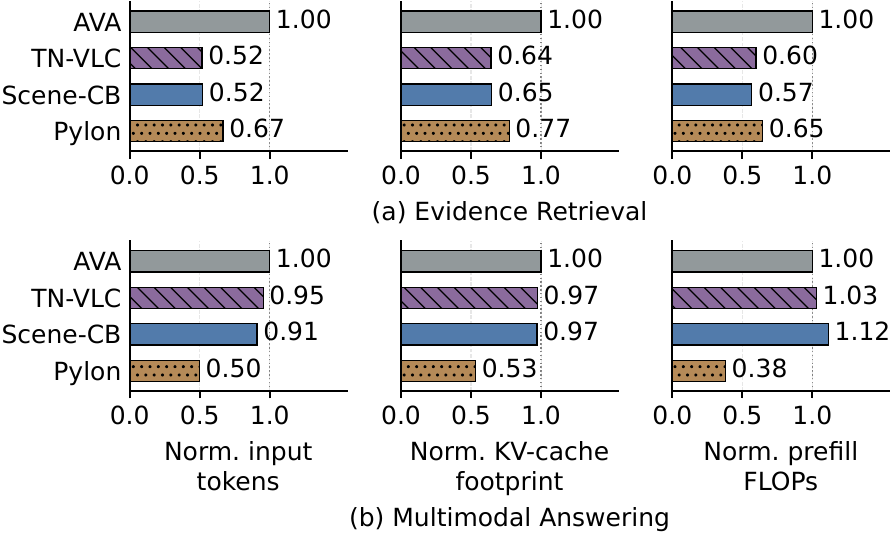}
    \vspace{-1.9em}
    \caption{Average resource consumption across three benchmarks using Qwen3-VL, normalized to AVA for each metric and stage.}
    \vspace{-1.3em}
    \label{fig:qwen3_resource_savings}
\end{figure}

\textbf{Resource consumption.}
Fig.~\ref{fig:qwen3_resource_savings} compares normalized input tokens, KV-cache footprint, and prefill FLOPs across the three benchmarks with Qwen3-VL. During evidence retrieval, \sys reduces these metrics by 23\%$\sim$35\% relative to AVA, although Scene-CB and TN-VLC incur lower costs under their evidence organization strategies. During multimodal answering, \sys achieves the lowest resource consumption across all systems, reducing input tokens and KV-cache footprint by 50\% and 47\% relative to AVA, respectively. Codec-native evidence organization reduces the volume of visual inputs, while KV state recovery further bypasses prefilling for reused and recovered visual tokens. Together, these mechanisms reduce prefill FLOPs by 62\%$\sim$66\% compared with the baselines.

\begin{figure}[t]
    \centering
    \includegraphics[width=\linewidth]{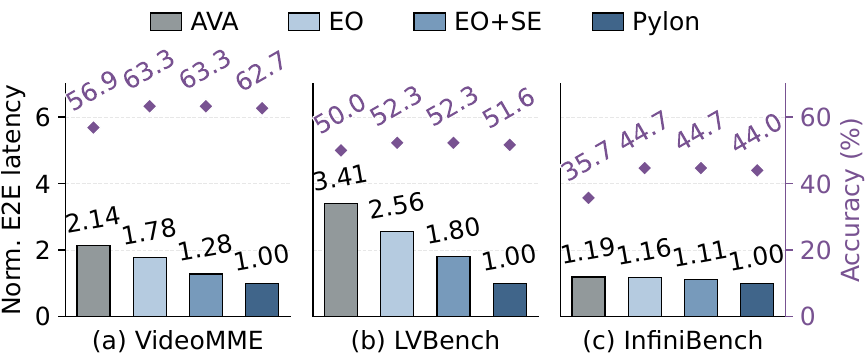}
    \vspace{-1.9em}
    \caption{Ablation study of evidence organization (EO), shared execution (SE), and state recovery using Qwen3-VL. Latency is normalized to \sys.}
    \vspace{-1em}
    \label{fig:qwen3_ablation}
\end{figure}

\textbf{Component ablation.}
Fig.~\ref{fig:qwen3_ablation} shows Qwen3-VL latency and accuracy as we incrementally enable codec-native evidence organization (EO), shared execution (SE), and anchor--delta state materialization on AVA. EO reduces retrieval tokens by 31.7\%$\sim$37.1\% and sampled frames by 48.6\%$\sim$53.4\%, cutting query latency by 2.5\%$\sim$24.9\% while improving accuracy by 2.3$\sim$9.0\,pp. Adding SE further reduces latency by 4.3\%$\sim$29.7\% by eliminating redundant visual encoding, with unchanged accuracy as each query preserves its retrieved evidence and independent reasoning context. Finally, anchor--delta state materialization reduces latency by another 9.9\%$\sim$44.4\% with only 0.6$\sim$0.7\,pp accuracy loss, as on-demand state recovery reduces visual encoding and prefill costs while retaining only keyframe anchors for reuse. Together, these mechanisms reduce latency by 16.0\%$\sim$70.7\% and improve accuracy by 1.6$\sim$8.3\,pp over AVA.

\vspace{-.7em}
\subsection{Effectiveness of State Recovery}
\label{sec:recovery_eval}

\begin{figure}[t]
    \centering
    \includegraphics[width=\linewidth]{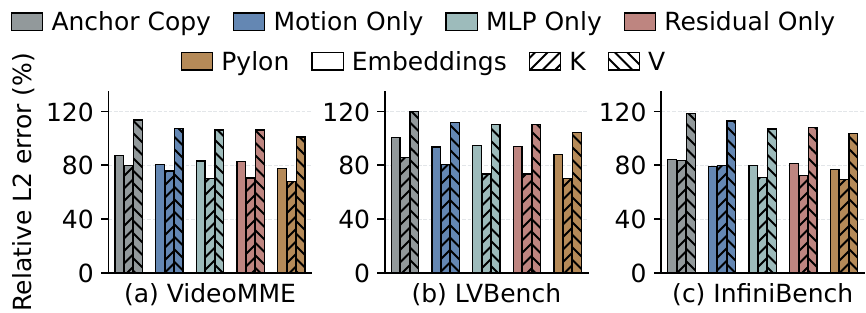}
    \vspace{-1.9em}
    \caption{Relative L2 errors of different recovery methods.}
    \vspace{-1.2em}
    \label{fig:relative_L2_CA_accuracy}
\end{figure}

\textbf{Codec-guided state recovery.}
Using Qwen3-VL across the three benchmarks, we compare \sys against four variants. \textit{Anchor Copy} directly copies keyframe states to dependent frames.
\textit{Motion Only} aligns anchor states using codec motion vectors without learned correction.
\textit{MLP Only} directly predicts dependent-frame states from anchor states without codec guidance. \textit{Residual Only} uses codec residual information to guide prediction without motion transport. In Fig.~\ref{fig:relative_L2_CA_accuracy}, Motion Only yields lower embedding errors than the other variants by capturing inter-frame spatial correspondences. MLP Only and Residual Only perform comparably and beat Motion Only on key states, showing that learned transformations capture the state changes better. By combining MV alignment with codec-guided learned correction, \sys obtains both benefits and achieves the lowest errors for embeddings, keys, and values across all three benchmarks.

\begin{table}[t]
    \centering
    \small
    \setlength{\tabcolsep}{1pt}
    \renewcommand{\arraystretch}{0.9}
    \caption{Comparison of shared and layer-wise KV predictors.}
        \vspace{-1em}
        \label{tab:predictor_comparison}
        \begin{tabular}{lcccc}
        \toprule
        \multirow{2}{*}{\textbf{Benchmark}} &
        \multicolumn{2}{c}{\textbf{Accuracy (\%)}} &
        \multicolumn{2}{c}{\textbf{Norm. Latency}} \\
        \cmidrule(lr){2-3}\cmidrule(lr){4-5}
        & Shared & Layer-wise & Shared & Layer-wise \\
        \midrule
        VideoMME   & 58.3 & \textbf{62.7} & 1.01 & 1.00 \\
        LVBench    & 43.9 & \textbf{51.6} & 0.98 & 1.00 \\
        InfiniBench & 43.0 & \textbf{44.0} & 1.00 & 1.00 \\
        \bottomrule
    \end{tabular}
    \vspace{-.5em}
\end{table}

\textbf{Layer-wise prediction.}
Tab.~\ref{tab:predictor_comparison} shows that layer-wise KV predictors improve accuracy by 4.4, 7.7, and 1.0\,pp on VideoMME, LVBench, and InfiniBench over a single shared predictor. While motion transport is identical across decoder layers, each layer transforms contextualized hidden states differently, so layer-wise predictors learn layer-specific corrections rather than approximating heterogeneous mappings with one model. With identical per-layer invocations, specialization adds parameters without extra compute, keeping latency differences within 2\%.

\textbf{Anchor-based state reuse.} To assess the benefits of anchor-based reuse over conventional state caching, we compare \sys with full-state caching (\emph{FullCache}) using Qwen3-VL on VideoMME, keeping all other mechanisms and configurations identical. \emph{FullCache} incurs 1.54$\times$ the multimodal answering latency and 1.11$\times$ the end-to-end latency of \sys, while achieving only 0.6\,pp higher accuracy (63.3\%). By retaining only keyframe anchors, \sys can cover more execution units within the same cache budget and recover dependent-frame states on demand, reducing recomputation with marginal accuracy loss.

\vspace{-.7em}
\subsection{Design Choices and Sensitivity}
\label{sec:sensitivity}

\begin{figure}[t]
    \centering
    \includegraphics[width=\linewidth]{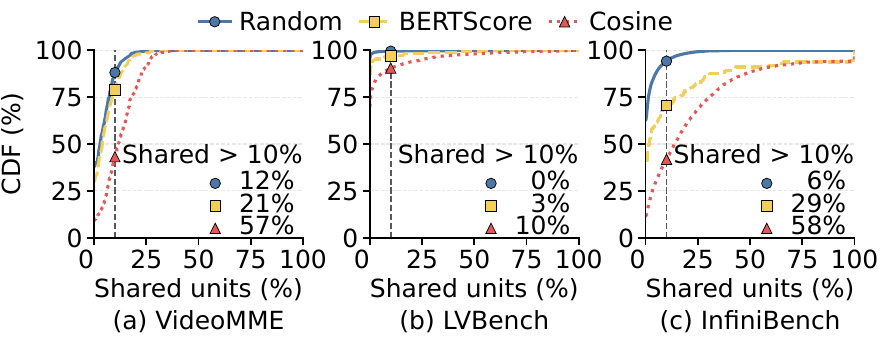}
    \vspace{-1.9em}
    \caption{Shared evidence under different grouping policies.}
    \label{fig:query_batch_shared_chunk}
    \vspace{-1.3em}
\end{figure}

\textbf{Query grouping policy.}
We compare three query grouping policies: cosine similarity, BERTScore~\cite{zhang2019bertscore}, and random grouping. Each policy forms groups of up to eight queries, and we measure the share of retrieved units reused within each group. In Fig.~\ref{fig:query_batch_shared_chunk}, 57\%, 10\%, and 58\% of cosine-based groups on VideoMME, LVBench, and InfiniBench share over 10\% of their units, versus 21\%, 3\%, and 29\% for BERTScore and 12\%, 0\%, and 6\% for random grouping. \sys therefore defaults to cosine similarity while remaining configurable.

\begin{figure}[t]
    \centering
    \includegraphics[width=\linewidth]{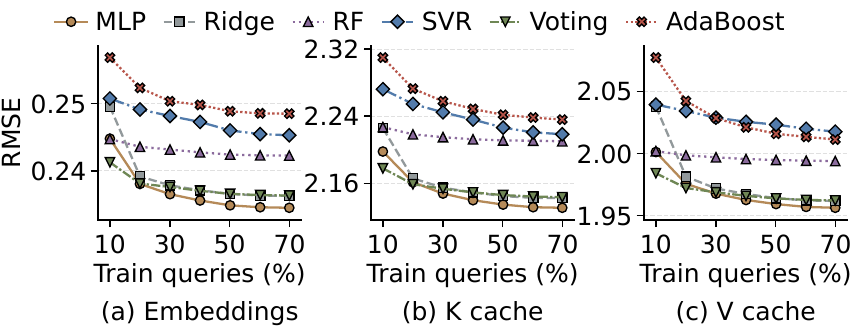}
    \caption{Prediction RMSE across regression methods and training-set sizes for visual and KV states.}
    \label{fig:codec_predictor_recovery_rmse}
    \vspace{-1.2em}
\end{figure}

\textbf{Predictor selection.}
We compare MLP~\cite{rumelhart1986learning}, ridge regression~\cite{hoerl1970ridge}, random forest (RF)~\cite{liaw2002classification}, support vector regression (SVR)~\cite{drucker1996support}, voting ensemble~\cite{dietterich2000ensemble}, and AdaBoost.R2~\cite{drucker1997improving}, using identical input features and recovery targets. We measure prediction accuracy using root mean squared error (RMSE) against reference states obtained through full model execution. In Fig.~\ref{fig:codec_predictor_recovery_rmse}, MLP achieves the lowest RMSE for visual, K, and V states at the largest evaluated training-set size. Based on these results, \sys adopts MLPs for state recovery.

\begin{figure}[t]
    \centering
    \includegraphics[width=\linewidth]{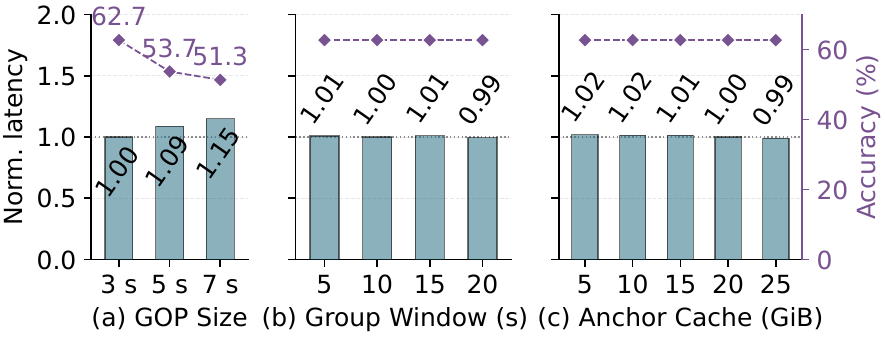}
    \vspace{-1.9em}
    \caption{Sensitivity to system configurations. Latency is normalized to the default configuration.}
    \label{fig:qwen3_parameter_sweeps}
    \vspace{-1.5em}
\end{figure}

We further examine the sensitivity of \sys to three system parameters using Qwen3-VL on VideoMME (Fig.~\ref{fig:qwen3_parameter_sweeps}).

\textbf{GOP size.}
In Fig.~\ref{fig:qwen3_parameter_sweeps}(a), raising the maximum GOP from 3\,s to 5\,s and 7\,s increases latency by 9\% and 15\% while dropping accuracy from 62.7\% to 53.7\% and 51.3\%. Mean unit duration grows from 2.4\,s to 3.4\,s and 4.1\,s, producing coarser evidence with more irrelevant content, while mean anchor distance expands from 1.4\,s to 2.1\,s and 2.8\,s, complicating state recovery. \sys therefore caps GOP duration at 3\,s while retaining adaptive keyframe boundaries.

\textbf{Grouping window.}
Fig.~\ref{fig:qwen3_parameter_sweeps}(b) shows that varying the grouping window from 5\,s to 20\,s results in normalized query latency between 0.99 and 1.01. A longer grouping window provides more opportunities for shared visual execution but increases the mean waiting time before multimodal answering from 4.2\,s to 14.9\,s. Despite the increased waiting time, end-to-end query latency remains nearly unchanged under the evaluated arrival rate of 1.72 queries/min.

\textbf{Anchor cache capacity.}
In Fig.~\ref{fig:qwen3_parameter_sweeps}(c), increasing GPU anchor cache capacity from 5 to 25\,GiB reduces normalized latency from 1.02 to 0.99, with unchanged accuracy. Hit rates remain 95.5\%$\sim$95.7\% across intra- and cross-query accesses. Shrinking capacity from 20 to 5\,GiB triggers 1,232 evictions but adds only 2.8\% more keyframe encodings, with no evictions at 15\,GiB or above, demonstrating robustness under tight cache budgets.

\vspace{-.7em}
\subsection{System Overheads}
\label{sec:overhead}

\textbf{Offline preparation.} 
\sys's codec preprocessing 
takes 0.4$\sim$7.8\,ms per GOP on 64 CPU cores, and 0.6$\sim$12.0\,s per video-hour across the three benchmarks. Given precomputed embeddings, index construction takes 3.3$\sim$3.9\,s per video-hour, while the retrieval index and retained codec metadata occupy 17 and 16\,MiB per video-hour, respectively. Per model--codec configuration, predictor initialization requires 12.2\,min of model service for reference state collection and 12.8\,min for fitting. All of these offline steps are performed once and amortized across all subsequent queries.

\begin{figure}[t]
    \centering
    \vspace{-.7em}
    \includegraphics[width=\linewidth]{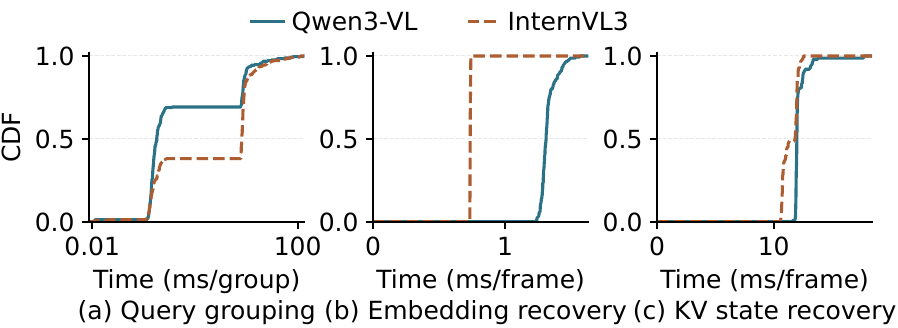}
    \vspace{-1.9em}
    \caption{Runtime overhead of query grouping and state recovery.}
    \vspace{-1.4em}
    \label{fig:runtime_overhead}
\end{figure}

\noindent\textbf{Online serving.}
Fig.~\ref{fig:runtime_overhead} shows the overhead of query grouping and state recovery across three benchmarks. Cosine-based query grouping incurs a median overhead below 10\,ms per group for both VLM families. Visual state recovery takes 0.7$\sim$1.3\,ms per frame, while KV state recovery takes about 12\,ms per frame due to layer-wise reconstruction. Both paths involve motion transport, feature projection, and lightweight MLP inference. Together, grouping and recovery are estimated to account for less than 0.1\% of end-to-end latency for Qwen3-VL and about 0.8\% for InternVL3.

\vspace{-.5em}
\subsection{Generalization across Codecs}
\label{sec:generalization}
To evaluate cross-codec generality, we extend metadata extraction to H.265~\cite{sullivan2012overview}. Under the same 3\,s maximum GOP, H.265 produces 6.7\% fewer GOPs than H.264. We retrain only the recovery predictors while leaving the predictor architecture and serving runtime unchanged. On VideoMME with Qwen3-VL, H.265 achieves 61.0\% accuracy versus 62.7\% for H.264, with comparable mean latency and 10.1\% lower median latency, confirming that \sys generalizes across H.264 and H.265 without runtime changes.

\vspace{-.8em}
\section{Related Work}
\label{sec:related_work}
\vspace{-.2em}

\textbf{Video evidence organization.}
Long-video analytics systems organize evidence using temporal chunks, scene segments, and semantic hierarchies for selective retrieval~\cite{kim2025salova,wang2025videotree,fu2026videostir}. AVA~\cite{yan2026ava} constructs an EKG over fixed-duration chunks, while recent approaches decouple indexing from evidence granularity or adapt retrieved context~\cite{jin2026coarse,ray2025metis}. VSS~\cite{haynes2021vss} and GOPAgen~\cite{chi2026gopagen} exploit codec structure for video storage and evidence retrieval, respectively. 
\sys complements these approaches by explicitly considering physical execution granularity in evidence organization, constructing semantic events over keyframe-aligned execution units to reduce evidence processing costs while maintaining answer accuracy (\cref{sec:each_comp}).

\noindent\textbf{Cross-query computation sharing.}
Existing serving systems exploit repeated inputs through prefix caching and non-prefix state reuse~\cite{zheng2024sglang,jin2025ragcache,agarwal2025cache,zhu2026subgcache}. Cortex~\cite{ruan2026cortex} enables semantic knowledge caching, while multimodal serving systems optimize execution through resource disaggregation and modality-aware scheduling~\cite{qiu2025modserve}.
EVA~\cite{xu2022eva} and VIVA~\cite{kang2022viva} reuse materialized inference results and cached embeddings, respectively, while \sys consolidates visual encoding over common codec-native units among concurrent queries, reducing query latency without affecting answer accuracy (\cref{sec:each_comp}).

\noindent\textbf{Visual and KV state management.}
Existing video inference approaches exploit temporal redundancy through compressed-domain processing, inter-frame computation reuse, and visual-token reduction~\cite{hwang2022cova,song2024cmc,hwang2025dejavu,zhang2026vlmcache,hyun2025multi}. CoPE-VideoLM~\cite{sarkar2026cope} learns compact visual tokens from codec primitives through model training. Other approaches optimize KV retrieval and compression~\cite{kim2026v,chen2026streamkv,xiao2026mukv}, context-aware reuse~\cite{yao2025cacheblend,qin2025vlcache,ma2026kamera}, and memory management~\cite{chen2026high,qin2025mooncake,xie2026strata}. HCache~\cite{gao2025fast} restores KV states from retained activations, while KVCodec~\cite{mi2026kvcodec} compresses materialized KV tensors using video codecs. CodecSight~\cite{zou2026codecsight} exploits codec metadata for visual pruning and selective KV refresh across streaming windows, while \sys recovers dependent-frame visual and KV states from sparsely retained keyframe anchors, reducing state materialization and retention costs across queries (\cref{sec:each_comp}, \cref{sec:recovery_eval}).
\vspace{-.8em}
\section{Conclusion}
\label{sec:conclusion}
\vspace{-.2em}

We presented \sys, a codec-native  serving system that leverages video codecs' anchor--delta structure to bridge semantic retrieval and physical execution in agentic video analytics. 
By organizing semantic events over keyframe-aligned execution units, \sys enables shared visual computation across queries and on-demand state materialization from retained keyframe anchors. 
Our results demonstrate that the structure of compressed videos provides a unified execution abstraction for efficient concurrent agentic video analytics.

\section*{Acknowledgments}
The authors thank the members of the HyScale lab at NTU Singapore for their constructive discussions and feedback on this work. This project is supported by the Ministry of Education, Singapore, under its Academic Research Funds Tier 1 RG110/25 and RS26/23, and A*STAR Graduate Scholarship.

\newpage
\bibliographystyle{plain}
\bibliography{refs}

\end{document}